\documentclass[twocolumn,tighten,usenames,dvipsnames,twocolappendix]{aastex631}

\usepackage{amsmath}
\usepackage{amssymb}
\usepackage{mathtools}
\usepackage{mathrsfs}
\usepackage{graphicx}
\usepackage{booktabs}
\usepackage{hyperref}
\usepackage{xspace}

\newcommand{\SgrA}{Sgr~A$^*$\xspace}

\def\m87{M87*}

\shorttitle{Gravitational Faraday Rotation}
\shortauthors{Salehi \& Broderick}

\begin{document}

\title{Gravitational Faraday Rotation in Photon Rings: A Probe of Frame Dragging in General Axisymmetric Spacetimes}

\correspondingauthor{Kiana Salehi}
\email{ksalehi@perimeterinstitute.ca}

\author[0009-0006-0070-1888]{Kiana Salehi}
\affiliation{Perimeter Institute for Theoretical Physics, 31 Caroline Street North, Waterloo, ON N2L 2Y5, Canada}
\affiliation{Department of Physics and Astronomy, University of Waterloo, 200 University Avenue West, Waterloo, ON N2L 3G1, Canada}
\affiliation{Waterloo Centre for Astrophysics, University of Waterloo, Waterloo, ON N2L 3G1, Canada}

\author[0000-0002-3351-760X]{Avery E. Broderick}
\affiliation{Perimeter Institute for Theoretical Physics, 31 Caroline Street North, Waterloo, ON N2L 2Y5, Canada}
\affiliation{Department of Physics and Astronomy, University of Waterloo, 200 University Avenue West, Waterloo, ON N2L 3G1, Canada}
\affiliation{Waterloo Centre for Astrophysics, University of Waterloo, Waterloo, ON N2L 3G1, Canada}

\begin{abstract}
Photon ring polarimetry offers a direct probe of frame dragging in the near horizon regime. We demonstrate this by exploring the gravitational Faraday rotation which is the rotation of a photon's polarization relative to a local basis transverse to its momentum. We show this in a broad class of stationary axisymmetric, and integrable spacetimes. For a distant observer, rays that complete progressively more half orbits near the unstable photon orbit produce successive photon rings, labeled by their image order, $n$. In the large $n$ limit, rays contributing to the $n$th and $(n+2)$th rings differ only by one complete orbit. We show that the additional polarization rotation over this cycle vanishes, while the electric-vector position angle (EVPA) difference measured approaches the azimuthal separation of the images, $\delta\pmod{\pi}$. We derive this quantity analytically for the observer along the axis of rotation, and show that it probes the frame-dragging at the critical unstable photon ring and therefore vanishes in the nonrotating limit. Furthermore, we also show the leading order corrections decay exponentially with $n$. 
This observable provides information complementary to the other near horizon observables such as the shadow size, the relative radii of the adjacent photon ring images and the time delay between the subsequent rings. Particularly, it is sensitive to frame dragging. Moreover, its achromatic gravitational contribution can be distinguished from wavelength-dependent plasma Faraday rotation through multifrequency polarimetry. We also show that the cancellation of polarization rotation over a complete polar cycle extends to circular, stationary, and axisymmetric spacetimes, including nonseparable ones, that admit a null geodesic confined to a timelike hypersurface $r=r_0$ with $\dot r=\ddot r=0$ throughout the orbit and polar motion between two turning points.
\end{abstract}


\section{Introduction}
\label{sec:introduction}

Horizon-scale observations of black holes provide a new opportunity to test gravity in the strong-field regime. Images of \m87 and \SgrA obtained by the Event Horizon Telescope reveal bright, ring-like emission surrounding a central brightness depression \citep{M87_PaperI,M87_PaperII,M87_PaperIII,M87_PaperIV,M87_PaperV,M87_papperVI,SgpaperI,SgpaperII,SGpaperIII,SgpaperIV,SgpaperV,SgpaperVI}. Although the observed emission depends on the structure and dynamics of the accreting plasma, its morphology is strongly influenced by null geodesics that pass close to the critical unstable photon shell \citep{Hilbert1917}. Photons that remain near this region for progressively longer times generate a sequence of increasingly narrow, higher-order images known as photon rings \citep{Darwin1959, Luminet1979,BroderickLoeb2006,Johnson2020}. In the large-order limit, these rings approach the critical unstable photon shell exponentially\footnote{The image of the critical region marks the edge of the central brightness depression on the observer's screen, famously known as the black hole shadow.} and acquire universal properties determined primarily by the spacetime geometry rather than by the detailed structure of the emitting region \citep{Salehi2024}.

Interpreting horizon-scale observations as tests of gravity requires a
framework that relates measured quantities directly to the underlying
spacetime geometry. Analyses based on particular choice of metric produce
constraints that depend on that chosen model, and the perturbative approaches which usually measure the deviation from general relativity
assume that these deviations are small. Such an assumption may typically not be
appropriate in the strong-field region near a black-hole horizon. Tests that presuppose small deviations are therefore intrinsically limited. It is
therefore useful to adopt a nonparametric and nonperturbative framework that
allows different observables to constrain the spacetime geometry without
selecting a specific alternative metric.

Such a framework was developed by \citet{Salehi2024} for the broad class of
stationary, axisymmetric, and integrable spacetimes which was first introduced by
\citet{Johannsen2013}. In this formulation, the geometry is described by four
arbitrary radial functions, $N(r)$, $B(r)$, $F(r)$, and $f(r)$ (see \autoref{sec:Critical_Orbits_and_Photon_rings} for reference). In this parametrization, $N(r)$ determines the location of the horizon, while $F(r)$ controls the rotational structure of the spacetime, including the ergosphere and frame dragging.
Throughout this work, we specialize to a distant observer located along the axis of rotation. Although this polar viewing geometry is idealized, it provides a useful approximation for \m87 , whose inferred inclination is approximately $17^\circ$.
Previous
applications of this framework explored the shadow size, the relative radii of the subsequent rings 
the time delay, and the azimuthal shift of photon rings
\citep{Salehi2024,Salehi2024b}. For a polar observer, the shadow radius
constrains $N'_\gamma$, while the radial instability of the critical orbit
probes an additional combination involving $N_\gamma$, $N'_\gamma$ and
$N''_\gamma/B^2_\gamma$. The time delay and azimuthal displacement supply
further information, with the latter providing access to $F_\gamma/N_\gamma$
and hence to the frame-dragging sector of the geometry. These results
demonstrate how different photon-ring observables can give insights on different
features of the spacetime within a model-agnostic framework and motivate
the search for additional observables which carry independent geometric information.

Rotational properties of the near-horizon geometry are particularly important because they make the mechanisms for extracting energy from black holes possible and can help explain the launching and properties of relativistic jets \citep{Blandford1977}. In the Penrose process, negative-energy states within the ergoregion allow rotational energy to be extracted \citep{Penrose1969}. In astrophysical systems, the Blandford--Znajek mechanism provides an electromagnetic channel for this extraction. Frame dragging twists magnetic fields supported by the surrounding plasma and drives an outward Poynting flux that can power relativistic jets . Although the efficiency and structure of such jets also depend strongly on the magnetic field and accretion flow, independent constraints on the underlying rotational geometry would provide valuable input for models of these processes \citep{Tchekhovskoy2011,McKinneyEtAl2012}. This motivates the search for horizon-scale observables that are directly sensitive to the rotational structure of the spacetime. The transport of photon polarization provides one such probe \citep{Agol1997,ConnorsStark1977,ConnorsEtAl1980,Himwich2020}.

In the geometric-optics approximation, the photon's vector of momentum follows a null geodesic and its polarization vector is parallel transported along that trajectory \citep{ConnorsEtAl1980}. Although the polarization is parallel transported, its components relative to a position-dependent transverse basis( with respect to the momentum vector) can change. The resulting rotation of the polarization angle is known as the gravitational Faraday rotation \citep{IshiharaEtAl1988}. Unlike Faraday rotation produced by a magnetized plasma, the gravitational contribution is achromatic in the geometric-optics limit \citep{Plebanski1960,MisnerEtAl1973}. It is therefore, in principle, distinguishable through multi-frequency polarimetry. However, the measured polarization also depends on the intrinsic polarization of the source and on polarized radiative transfer through the surrounding plasma \citep{M87_paperVIII,SgrA_Paper_VIII}

Higher-order photon rings provide a natural setting in which to isolate the geometric contribution. A ray producing the $n$th ring completes $n$ half-orbits near the unstable photon orbit before escaping toward the observer. We focus on comparing the $n$th and $(n+2)$th rings because, in the highly lensed limit, their trajectories differ by one additional complete polar cycle at the critical photon orbit. This comparison isolates the effect of the additional cycle on the observed polarization. For the polar viewing geometry considered here, we show that the limiting difference between their electric-vector position angles (EVPAs), measured relative to fixed axes on the observer's screen, is determined by the azimuthal displacement of their images. This relation provides a polarimetric probe of frame dragging near the critical photon orbit. The comparison between adjacent image orders is discussed separately in \autoref{sec:discussion}.

Previous analyses of photon-ring polarization have largely focused on Kerr \citep{Connors1980,Agol1997,Nouri-Zonoz1999, Gelles2021,Himwich2020} or on other specific alternative spacetimes, including regular
Bardeen and Hayward black holes \citep{Liu2022},
Kerr--Newman black holes \citep{Li2026},
and black holes in scalar--tensor--vector and
four-dimensional Gauss--Bonnet gravity
\citep{Qin2022}. While such calculations determine the polarization rotation for a particular geometry, they do not in general reveal which independent features of the spacetime are responsible for it. Therefore, it remains unclear which parts of a general stationary and axisymmetric geometry control the polarization rotation. By instead working within a broader stationary, axisymmetric, and integrable parametrization in which the radial metric functions can vary independently, we can identify the which specific part of the geometry controls each observable. This allows us to determine which properties of the spacetime are directly probed by the polarization rotation, rather than only evaluating the effect for a chosen metric. This is the question we address in this work. 

The remainder of this paper is organized as follows. In  \autoref{sec:Critical_Orbits_and_Photon_rings}, we review the spacetime geometry, polar critical photon orbit, and radial instability in our framework. In  \autoref{sec:polarization_precession}, we derive the polarization precession accumulated during a complete critical orbit. We then obtain the leading near-critical correction and discuss its asymptotic behavior. Finally, we examine the connection with frame dragging and jet launching processes and the prospects and challenges associated with extracting the gravitational contribution from future polarimetric observations in \autoref{sec:discussion}.




\section{Critical Photon Orbits and Photon Rings}
\label{sec:Critical_Orbits_and_Photon_rings}

We employ the general spacetime formulation presented by \citet{Salehi2024}, based on the broad class of stationary, axisymmetric spacetimes introduced by \citet{Johannsen2013}. In this framework, the geometry is described by four arbitrary radial functions, $N(r)$, $B(r)$, $F(r)$, and $f(r)$. This family is constructed such that the Hamilton--Jacobi equation for geodesic motion is separable. Consequently, in addition to the conserved energy $E$ and axial angular momentum $L_z$ associated with stationarity and axisymmetry,
respectively, the spacetime admits a modified Carter constant $Q$ \citep{Carter1968}.  The existence of these three conserved quantities means that null-geodesic motion is fully integrable. In coordinates $x^\mu=(t,r,\theta,\phi)$, the line element is
\begin{equation}
\begin{split}
ds^2={}&
-\frac{\widetilde{\Sigma}N^2(r)}
{\left[r-a^2F(r)\sin^2\theta\right]^2}
\left(dt-a\sin^2\theta\,d\phi\right)^2
\\
&+
\frac{\widetilde{\Sigma}\sin^2\theta}
{\left[r-a^2F(r)\sin^2\theta\right]^2}
\left[aF(r)\,dt-r\,d\phi\right]^2
\\
&+
\frac{\widetilde{\Sigma}}{r^2}
\frac{B^2(r)}{N^2(r)}\,dr^2
+
\widetilde{\Sigma}\,d\theta^2,
\end{split}
\label{eq:metric}
\end{equation}
where
\begin{equation}
\widetilde{\Sigma}
=
r^2+a^2\cos^2\theta+f(r).
\label{eq:sigma-tilde}
\end{equation}
Here, $a$ denotes the dimensionless spin parameter, $a=J/M$, where $M$ and $J$ are the mass and angular
momentum. Specific choices of the free functions introduced above recover Kerr and a variety of different spacetimes, as summarized in Table~1 of \citet{Salehi2024}.

Null rays reaching a polar observer have vanishing angular momentum, $L_z=0$. Moreover, because the photon momentum can be rescaled by its conserved energy, we normalize all conserved quantities by $E$ and set $E=1$ throughout this work.
Under these assumptions, the geodesic equation for the radial coordinate can be derived from the Equation~(35) of \citet{Johannsen2013} which in this case reduces to
\begin{equation}
\dot{r}^{\,2}
=
\frac{r^4}{\widetilde{\Sigma}^{\,2}B^2(r)}
\left[
1-
\frac{\left(Q+a^2\right)N^2(r)}{r^2}
\right].
\label{eq:polar-radial-geodesic}
\end{equation}

Here we briefly review the properties of the near-critical null trajectories responsible for generating the high-order lensed images associated with photon rings, following \citet{Salehi2024b}. These results will provide the geometric foundation for the polarization analysis developed in the following sections.

The spacetime admits an unstable spherical photon orbit at $r=r_\gamma$, along which the radial coordinate remains constant while the polar coordinate may vary. This orbit therefore satisfies
\begin{equation}
\dot r=0,
\qquad
\ddot r=0,
\label{eq:critical-orbit-conditions}
\end{equation}
which, overdots denote derivatives with respect to the 
affine parameter $\lambda$.
Applying these conditions to \autoref{eq:polar-radial-geodesic} gives
\begin{align}
r_\gamma
&=
\frac{N_\gamma}{N'_\gamma},
\label{eq:critical-radius}
\\
Q_\gamma
&=
\frac{1}{\left(N'_\gamma\right)^2}-a^2,
\label{eq:critical-carter}
\end{align}
where
\begin{equation}
N_\gamma\equiv N(r_\gamma),
\qquad
N'_\gamma
\equiv
\left.\frac{dN}{dr}\right|_{r_\gamma}.
\end{equation}

The critical spherical photon orbit separates null rays that are captured by the compact object from those that escape to infinity. The projection of the corresponding critical rays onto the image plane of a distant observer defines the boundary of the black-hole shadow, which is associated with the central brightness depression in the observed image. For a polar observer, this boundary is circular, with shadow radius
$R_\infty=\sqrt{Q_\gamma+a^2}=1/N'_\gamma$ as derived by \citet{Salehi2024}.

The spherical photon orbit is radially unstable. A photon located exactly on
the critical orbit remains at $r=r_\gamma$. However, a photon with even a small
radial displacement will gradually move away from this orbit. To describe this
behavior, we write the radial coordinate of a near-critical ray as
$r=r_\gamma+\delta r$, where $|\delta r|\ll r_\gamma$. If its initial
displacement is $\delta r_0$, the linearized radial dynamics give
\begin{equation}
\delta r_n=\delta r_0 e^{\gamma n},
\label{eq:radial-instability}
\end{equation}
where $\gamma$ is the Lyapunov exponent and $n$ is the number of half-orbits
completed near the compact object. The Lyapunov exponent therefore measures
how rapidly neighboring photon trajectories separate from the critical orbit.

~\autoref{eq:radial-instability} describes the growth of the displacement
along a single photon trajectory. The ray remains close to the critical orbit
only while $\delta r_n$ is sufficiently small. Once the displacement reaches
some value $\delta r_{\rm max}$, the near-critical approximation breaks down
and the ray escapes toward the observer. A ray that completes $n$ half-orbits
before escaping must therefore have an initial displacement of approximately
\begin{equation}
\delta r_0
\simeq
\delta r_{\rm max}e^{-\gamma n},
\label{eq:initial-ring-displacement}
\end{equation}
Thus, rays that complete more half-orbits must initially pass exponentially
closer to $r_\gamma$.

After leaving the vicinity of the critical orbit, these rays propagate
toward the observer and produce higher-order lensed images. For an
extended emitting region, these images form photon rings. The order
$n$ labels the number of half-orbits completed by the corresponding
ray. As $n$ increases, the image radii approach the shadow radius
$R_\infty$ exponentially. The relation between successive rings also
involves an azimuthal displacement and a time delay
\citep{Salehi2024b}.

For a fixed emission point, each image order contributes an individual
image point to the corresponding photon ring. Here we compare the
$n$th- and $(n+2)$th-order images of this same emission point, whose
trajectories differ, in the critical limit, by one additional complete
polar cycle near $r_\gamma$.

After a complete polar cycle, a critical ray returns to the same
$r$, $\theta$. However, it generally
advances in both $t$ and $\phi$, and therefore does not return to its
initial spacetime position. For $L_z=0$, 
the temporal, polar and azimuthal
velocities satisfy,
\begin{align}
\widetilde\Sigma_\gamma\dot t
&=\frac{r_\gamma^2}{N_\gamma^2}-a^2\sin^2\theta,\\
\widetilde\Sigma_\gamma\dot \theta&=\pm \sqrt{R_\infty^2-a^2\sin^2\theta },\\
\widetilde\Sigma_\gamma\dot\phi
&=a\left(\frac{r_\gamma F_\gamma}{N_\gamma^2}-1\right),
\end{align}
where $\widetilde\Sigma_\gamma(\theta)
=\widetilde\Sigma(r_\gamma,\theta)$ and $F_\gamma=F(r_\gamma)$. 
The regular azimuthal advance during one full polar cycle is therefore
\begin{align}
\delta
&=4\int_0^{\pi/2}\frac{\dot\phi}{|\dot \theta|}\,d\theta
\nonumber\\
&=4a\left(\frac{F_\gamma}{N_\gamma}
          -\frac{N_\gamma}{r_\gamma}\right)K(m_\gamma),
\label{eq:critical-azimuthal-shift}
\end{align}
where
\begin{equation}
m_\gamma=\frac{a^2N_\gamma^2}{r_\gamma^2}
=a^2N_\gamma'^2.
\end{equation}
Here $K(m)$ is the complete elliptic integral of the first kind,
with $m$ its parameter. At each pole, the usual spherical coordinate
patches require an azimuthal change of $\pi$. These two coordinate
jumps add a full $2\pi$ over the cycle and do not change the final
azimuthal position. Thus, $\delta$ gives the endpoint displacement
modulo $2\pi$.

Similarly, the elapsed coordinate time is
\begin{equation}
T=4\int_0^{\pi/2}\frac{\dot t}{|\dot \theta|}\,d\theta
=4R_\infty E(m_\gamma),
\label{eq:critical-cycle-time}
\end{equation}
where $E(m)$ is the complete elliptic integral of the second kind
and $R_\infty=r_\gamma/N_\gamma$. Starting at the equatorial plane
at $P=(t_P,r_\gamma,\pi/2,\phi_P)$, the ray therefore reaches
\begin{equation}
Q=(t_P+T,r_\gamma,\pi/2,\phi_P+\delta)
\label{eq:critical-cycle-endpoints}
\end{equation}
after one full polar cycle.
The points $P$ and $Q$ provide the critical reference endpoints
for comparing the two near-critical rays.

\begin{figure}[t]
\centering
\includegraphics[width=0.75\columnwidth]{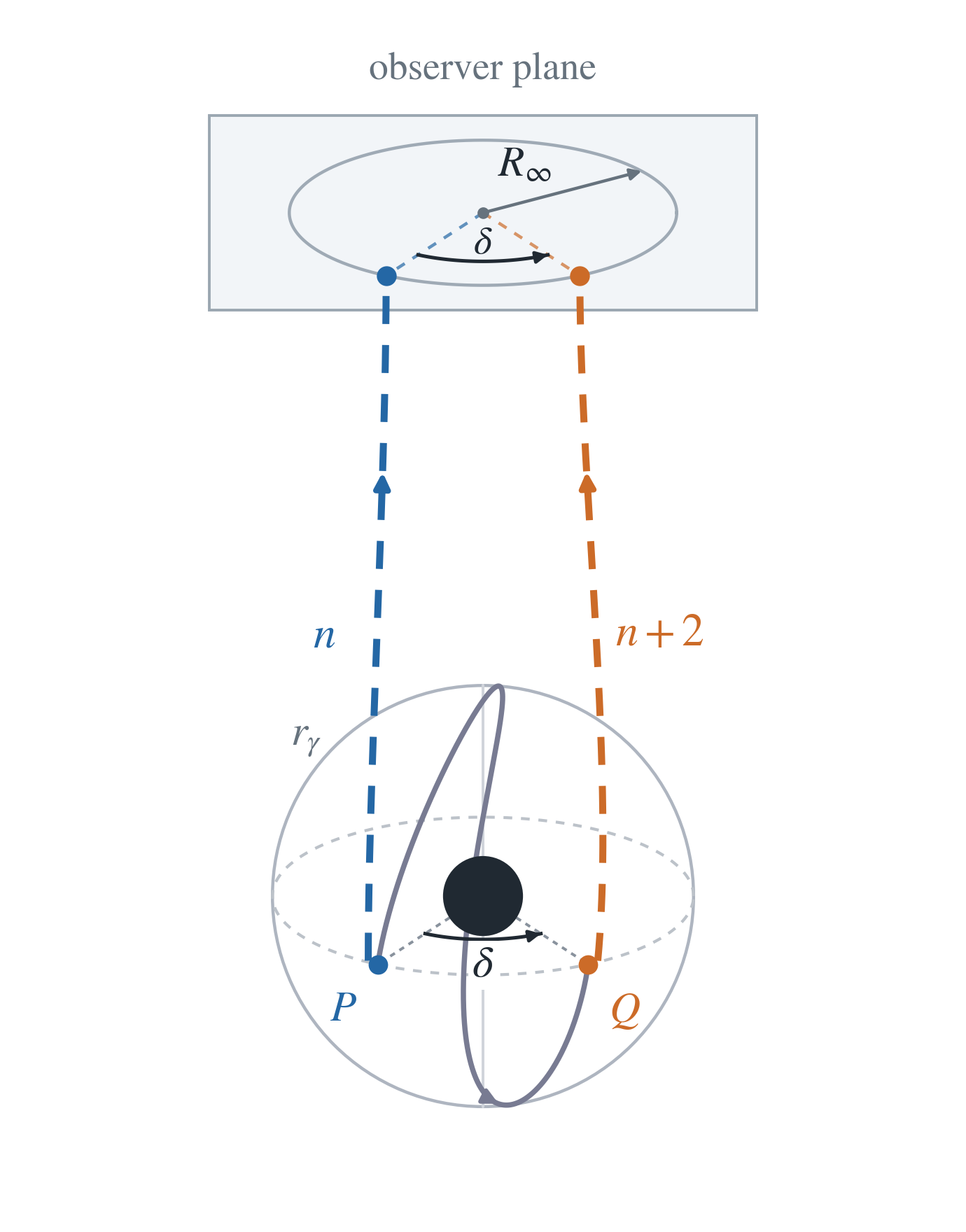}
\caption{Schematic comparison of the $n$th- and $(n+2)$th-order images of
a single emission point in the large-$n$ limit. The complete rays undergo
$n$ and $n+2$ half-orbits near the critical photon orbit, respectively.
The solid gray curve shows this additional full polar cycle from $P$
to $Q$, which produces the azimuthal angle $\delta$ at $r=r_\gamma$.
The dashed blue and orange curves schematically indicate continuation
to the observer; the other near-critical windings are omitted for clarity. Thus,
the orange and blue dashed lines do not depict direct geodesics from $P$ and $Q$ to the
screen. For a polar observer,
the relative axial rotation appears as the same angular separation
$\delta$ between the limiting image positions at the shadow radius
$R_\infty$.}
\label{fig:near_critical_propagation}
\end{figure}

In the large-$n$ limit, the trajectory producing the
$(n+2)$th-order image can be viewed as the trajectory producing the
$n$th-order image with one additional complete polar cycle near the
critical orbit. This extra cycle carries the ray from $P$ to $Q$,
introducing the azimuthal advance $\delta$ and time delay $T$.
The remaining outgoing portion is then an axially rotated and
time-translated copy of that of the lower-order ray. Because the
spacetime is axisymmetric, both outgoing rays undergo the same
subsequent azimuthal deflection, so their relative displacement
remains $\delta$. For a polar observer, this becomes an equal angular
separation between their image positions, as illustrated in
\autoref{fig:near_critical_propagation}. 
This geometric correspondence provides the basis for comparing
the polarization of the two images in the following section.

\section{Polarization Precession along the Critical Photon Orbit}
\label{sec:polarization_precession}

Using the geometric correspondence established in \autoref{sec:Critical_Orbits_and_Photon_rings}, we compare the $n$th and $n+2)$th order images of the same emission event. We calculate the polarization rotation over the additional complete polar cycle and relate it to the observed EVPA difference.

In the geometric-optics approximation, each light ray follows a null geodesic
with tangent vector
\begin{equation}
k^\mu=\frac{dx^\mu}{d\lambda},
\end{equation}
where $\lambda$ is an affine parameter. The corresponding polarization vector
$f^\mu$ is transverse to the photon momentum and is parallel transported along
the ray:
\begin{equation}
k_\mu f^\mu=0,
\qquad
\nabla_k f^\mu=0,
\label{eq:polarization-transport}
\end{equation}
where $\nabla_k \equiv k^\nu\nabla_\nu$ denotes the covariant derivative along the ray.
\citep{Plebanski1960,MisnerEtAl1973}.
Because $k^\mu$ is null, the transformation
\begin{equation}
f^\mu\longrightarrow f^\mu+Ck^\mu
\label{eq:polarization-gauge}
\end{equation}
does not change the physical polarization . If the transformed polarization
vector is also required to remain parallel transported, then $C$ must satisfy
$\nabla_kC=0$ and is therefore constant along the geodesic. The
component of $f^\mu$ parallel to $k^\mu$ is consequently a gauge degree of
freedom and has no projection onto the observer's screen.

\begin{figure}[t]
\centering
\includegraphics[width=0.95\columnwidth]{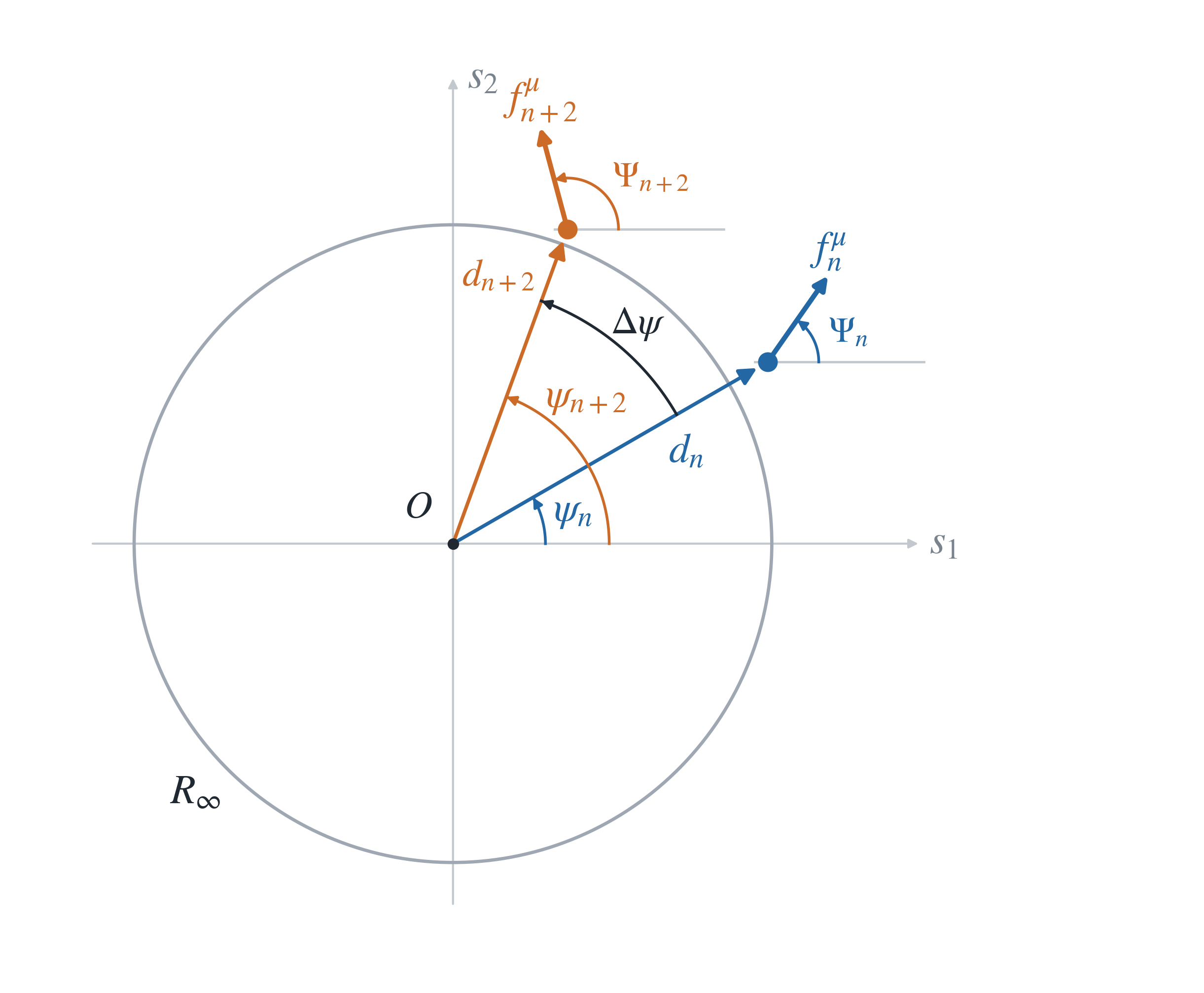}
\caption{Screen positions of the $n$th and $(n+2)$th-order images
of a single emission point for a distant polar observer. Relative to
the screen basis $\{s_1,s_2\}$, each image has radial distance
$d_j$ from the screen center, $O$, and position angle $\psi_j$.
The label $\Psi_j(d_j,\psi_j)$ denotes the electric-vector position
angle (EVPA) at that image, measured relative to $s_1$.
The circle marks the shadow boundary of radius $R_\infty$.
The radial offsets are exaggerated for clarity.
As $n\to\infty$, both image radii approach $R_\infty$, while their
angular separation $\Delta\psi=\psi_{n+2}-\psi_n$ approaches
$\delta$ modulo $2\pi$.}
\label{fig:observer_image_coordinates}
\end{figure}

To define the observed polarization angle, we introduce an orthonormal screen
basis $\{s_1^\mu,s_2^\mu\}$ satisfying
\begin{equation}
s_A^\mu k_\mu=0,
\qquad
s_A^\mu s_{B\mu}=\delta_{AB},
\qquad
A,B\in\{1,2\}.
\label{eq:screen-basis}
\end{equation}
After normalizing its transverse component, the polarization vector at the
observer can be decomposed as
\begin{equation}
f^\mu
=
\cos\Psi\,s_1^\mu
+
\sin\Psi\,s_2^\mu
+
Ck^\mu,
\label{eq:observer-polarization}
\end{equation}
 where $\Psi$ is the electric-vector position angle (EVPA), measured
relative to $s_1^\mu$ and defined modulo $\pi$. For each image
$j\in\{n,n+2\}$, $d_j$ denotes its radial distance from the screen
center, $\psi_j$ its position angle measured from the $s_1$ axis,
and $\Psi_j$ its EVPA, as illustrated in
\autoref{fig:observer_image_coordinates}.

We define the EVPA difference between the two images as
\begin{equation}
\Delta\Psi^{(n)}
\equiv\Psi_{n+2}-\Psi_n
\pmod{\pi}.
\label{eq:two-image-polarization-difference}
\end{equation}
For highly lensed images $\Delta \Psi^{(n)}$ reaches its critical limit, $\Delta\Psi_{\rm crit}$.

\begin{figure}[ht]
\centering
\includegraphics[width=\columnwidth]{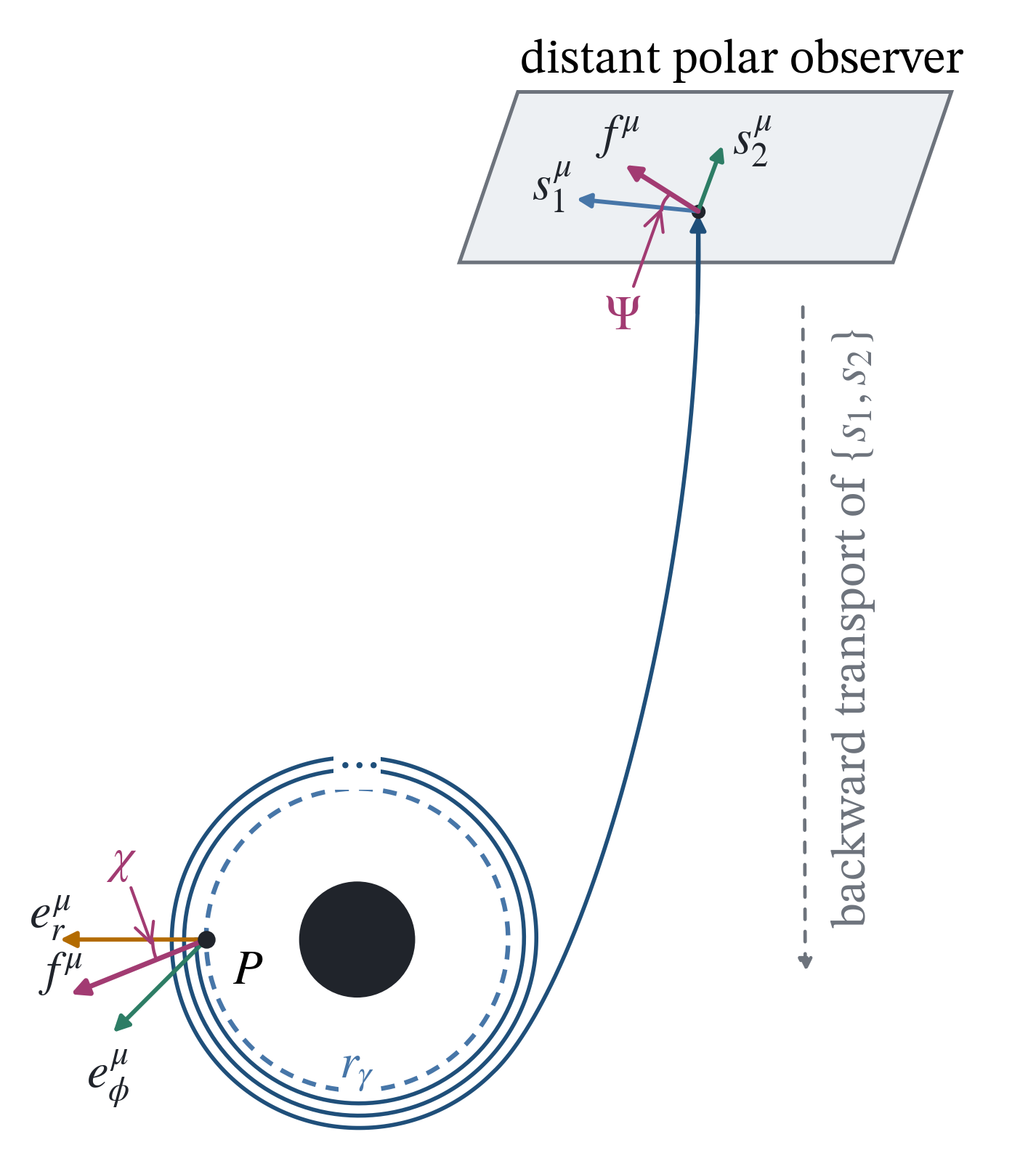}
\caption{The observer's screen basis can be parallel transported backwards to point P close to the compact object. at point P we are interested in finding the extra graviational farady rotation that a ray gets as it rotates around the central object which would be $\chi_{n+2}-\chi_n$ this quantity since it is a sucstraction of the angle between two vectors is the same for the $\{e_r,e_\phi\}$ basis and the $\{s_1,s_2\}$ basis. Therefore, we only shows the $\{e_r,e_\phi\}$ basis at the point P}
\label{Fig:critical_orbit_polarization}
\end{figure}

As illustrated in \autoref{Fig:critical_orbit_polarization} the observer's screen basis $\{s_1^\mu,s_2^\mu\}$ can be parallel
transported backwards along the outgoing portion of the ray to
the near-critical region. Since both the polarization vector and
this basis are parallel transported, their relative angle is
preserved along this portion of the trajectory. This provides
a reference near $r_\gamma$ directly related to the polarization
angle measured by the observer.

For the calculation along the critical orbit, it is convenient to introduce a local orthonormal transverse basis $\{e_r^\mu,e_\phi^\mu\}$. This basis allows us to calculate the polarization
rotation without explicitly solving for the backwards-transported
observer basis. Relating this rotation to the observed EVPA difference also requires accounting for the relative orientation of the reference frames at the endpoints $P$ and $Q$. We establish this relation after evaluating the rotation over a complete polar cycle.


For the polar critical orbit, $L_z=0$ and the covariant photon momentum
takes the form $k_\mu=(-1,0,k_\theta,0)$, with the normalization $E=1$.
A convenient local transverse basis away from the poles is
\begin{align}
e_r^\mu
&=\left.\frac{1}{\sqrt{g_{rr}}}(0,1,0,0)\right|_{r_\gamma},
\\
e_\phi^\mu
&=\left.\frac{1}{\sqrt{g_{\phi\phi}}}(0,0,0,1)
\right|_{r_\gamma}.
\label{eq:critical_transverse_basis}
\end{align}
These vectors satisfy $e_A\cdot e_B=\delta_{AB}$ and
$k_\mu e_A^\mu=0$. They may be completed to a local null tetrad
$\{k^\mu,\ell^\mu,e_r^\mu,e_\phi^\mu\}$ with
$k\cdot\ell=-1$ and $\ell\cdot e_A=0$.
Unlike the parallel-transported observer basis, this local basis can rotate
along the trajectory.

On a segment that does not cross a pole, the polarization may be written as
\begin{equation}
f^\mu
=\cos\chi\,e_r^\mu+\sin\chi\,e_\phi^\mu+C_2k^\mu.
\label{eq:critical_polarization}
\end{equation}
Using $\nabla_k f=0$, the local evolution of the transverse angle is
\begin{equation}
\omega\equiv\frac{d\chi}{d\lambda}
=e_r\cdot\nabla_k e_\phi
=-\left.
\frac{k^t\partial_r g_{t\phi}
      +k^\phi\partial_r g_{\phi\phi}}
     {2\sqrt{g_{rr}g_{\phi\phi}}}
\right|_{r_\gamma}.
\label{eq:angle_evolution}
\end{equation}
which generally can be nonzero \citep{salehi2026}.

The azimuthal vector in \autoref{eq:critical_transverse_basis} is undefined
on the rotation axis. When the ray crosses a pole, the usual spherical
coordinate patches are related by an azimuthal change of $\pi$.
The one-sided limits of the local basis consequently satisfy
\begin{equation}
e_r^+=e_r^-,
\qquad
e_\phi^+=-e_\phi^-.
\label{eq:critical-pole-transition}
\end{equation}
Starting at the equatorial plane and moving northward, a continuous
transverse frame along the ray is therefore
\begin{equation}
E_1^\mu=e_r^\mu,
\qquad
E_2^\mu=s\,e_\phi^\mu,
\label{eq:critical-continuous-frame}
\end{equation}
where $s=+1,-1,-1,+1$ on the four successive legs
$\mathrm{eq}\to\mathrm{N}$, $\mathrm{N}\to\mathrm{eq}$,
$\mathrm{eq}\to\mathrm{S}$, and $\mathrm{S}\to\mathrm{eq}$.
The sign changes compensate the coordinate discontinuities of
$e_\phi^\mu$; the frame itself remains continuous.

Let $\widetilde\chi$ be a continuous real shift of the polarization angle
in this frame. On each coordinate patch,
\begin{equation}
\frac{d\widetilde\chi}{d\lambda}=s\,\omega.
\label{eq:continuous-angle-evolution}
\end{equation}
We denote by \(\chi\) the polarization angle in the coordinate transverse basis $\{e_r,e_\phi\}$, and by \(\widetilde\chi\) the angle in the continuous transverse frame $\{e_r,s e_\phi\}$. Away from the poles, these angles satisfy \(\widetilde\chi=s\chi\pmod{\pi}\). At a pole crossing, $e_\phi$ and $s$ both reverse sign, so the continuous frame extends smoothly across the axis.
It is useful to introduce the positive polar speed
\begin{equation}
v(\theta)\equiv|\dot\theta|
=\frac{\sqrt{r_\gamma^2-a^2N_\gamma^2\sin^2\theta}}
       {N_\gamma\widetilde\Sigma_\gamma(\theta)},
\label{eq:theta_dot}
\end{equation}
(see \cite{Johannsen2013}). The signed velocity is
$\dot\theta=-v$ on the first leg and $\dot\theta=+v$ on the
second. At fixed $r_\gamma$, the local rate $\omega$ has the same
value at a given $\theta$ on both legs, since
\autoref{eq:angle_evolution} does not depend on the sign of $k^\theta$.
Thus, defining
\begin{equation}
I=\int_0^{\pi/2}\frac{\omega(\theta)}{v(\theta)}\,d\theta,
\end{equation}
the accumulated rotation during the northern excursion is
\begin{align}
\Delta\widetilde\chi_{\rm N}
&=\int_{\pi/2}^{0}\frac{\omega}{-v}\,d\theta
  +\int_0^{\pi/2}\frac{-\omega}{v}\,d\theta
\nonumber\\
&=I-I=0.
\label{eq:rotation_integral}
\end{align}
Equatorial reflection symmetry gives the same cancellation for the
southern excursion. The full-cycle rotation relative to the continuous
frame is consequently
\begin{equation}
\Delta\chi_{\rm crit}
\equiv\int_{\lambda_P}^{\lambda_Q}s\,\omega\,d\lambda
=0.
\label{eq:critical-polarization-rotation}
\end{equation}
The result \(\Delta\chi_{\rm crit}=0\) implies that the polarization makes the same angle with the local frame at \(P\) and \(Q\). These frames, and the corresponding outgoing rays, are related by the axial rotation \(\delta\). Accounting for this rotation on the observer’s screen therefore gives
\begin{equation}
  \lim_{n\to\infty}
\left[
(\Psi_{n+2}-\psi_{n+2})-(\Psi_n-\psi_n)
\right]=0  \pmod{\pi}
\end{equation}
Here, $\Psi_j-\psi_j$ is the EVPA measured relative to the radial direction through image $j$.

The EVPA difference measured relative to fixed axes on the observer’s screen therefore approaches the azimuthal advance,
\begin{equation}
\Delta\Psi_{\rm crit}
=\delta
=4a\left(
\frac{F_\gamma}{N_\gamma}
-\frac{N_\gamma}{r_\gamma}
\right)K(m_\gamma).\pmod{\pi}
\end{equation}
The second term can be expressed as
$N_\gamma/r_\gamma=1/R_\infty$, where $R_\infty$ is the
polar shadow radius, while the elliptic-integral parameter
is $m_\gamma=a^2/R_\infty^2$.
The appearance of the shadow radius reflects the role of
the critical impact parameter in the photon's polar motion,
over which the azimuthal dragging accumulates.
For a specified spin, a measurement of the shadow radius
fixes these factors, leaving the EVPA difference sensitive
to $F_\gamma/N_\gamma$.
The same ratio also enters the stationary-limit condition,
$a^2[F(r)/N(r)]^2\sin^2\theta=1$, connecting this observable
to the metric functions that determine the ergosurface,
as discussed in \autoref{subsec:gfr-frame-dragging}.

\section{Polarization Precession Near the Critical Orbit}
\label{sec:near-critical-polarization}


The result of the previous section describes the precession of the polarization vector accumulated by a photon as it completes one full orbit around the central object at $r_\gamma$. This quantity determines the gravitational Faraday rotation in the highly lensed regime. However, although the highly lensed rings approach the critical orbit exponentially, their corresponding geodesics do not lie exactly at $r_\gamma$. The leading correction to the polarization precession due to a small deviation, $\xi^\mu$, from the critical geodesic is considered below.
\begin{equation}
    \Delta\chi = \Delta \chi_{crit} + \Delta \chi_1 + \mathcal{O}(\xi^2),
\end{equation}
where, $\mathcal{O}(\xi^2)$ represents terms of second and higher order in the deviation from the critical geodesic.

\begin{figure}[ht]
\centering
\includegraphics[width=\columnwidth]{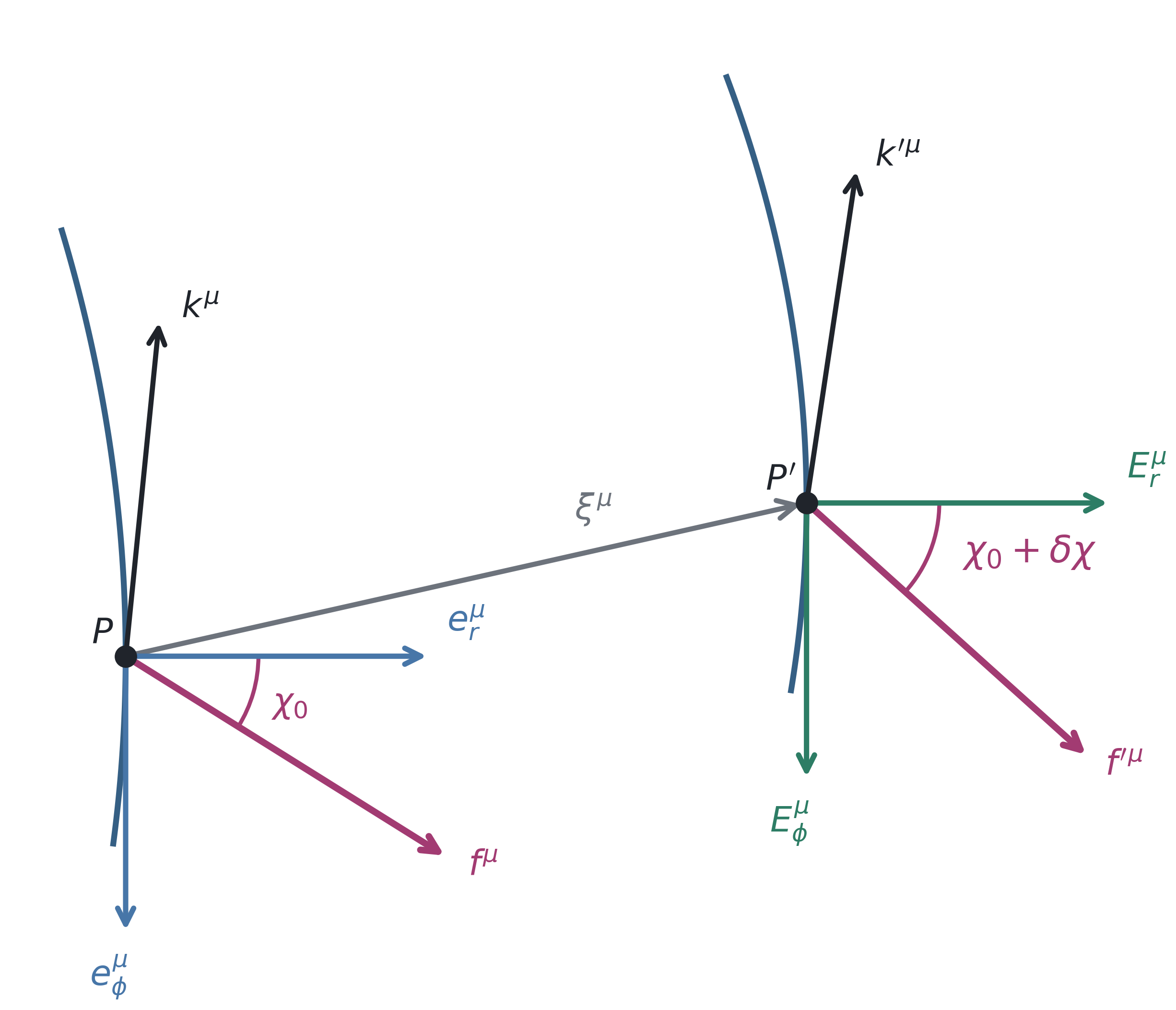}
\caption{The polarization vectors $f^\mu$ and $f'^\mu$ are expressed relative to the local transverse screen bases $\{{e_r^\mu,e_\phi^\mu}\}$ at $P$ and $\{{E_r^\mu,E_\phi^\mu}\}$ at $P'$. These points are separated by the deviation vector $\xi^\mu$. Additionally, the null 4 vector of momentum at each points are demonstrated as $k^\mu$ and $k'^\mu$, respectively. }
\label{Fig:polarization_deviation}
\end{figure}

Consider two neighboring geodesics near the critical orbit, at points $P$ and $P'$ separated by the deviation vector $\xi^\mu$ as shown in \autoref{Fig:polarization_deviation}. Since the physical polarization is unchanged under the null-gauge transformation $f^\mu\rightarrow f^\mu+Ck^\mu$, the polarization vectors at the two points can be written as
\begin{equation}
\begin{split}
\left.f^\mu\right|_{P}
&=
\cos\chi_0\,\left.e_r^\mu\right|_{P}
+
\sin\chi_0\,\left.e_\phi^\mu\right|_{P}
+
C\left.k^\mu\right|_{P},
\\
\left.f^\mu\right|_{P'}
&=
\cos(\chi_0+\delta\chi)\,
\left.E_r^\mu\right|_{P'}
+
\sin(\chi_0+\delta\chi)\,
\left.E_\phi^\mu\right|_{P'} +\\
&\,\,\,\,\,\,\,\, C'\left.k'^\mu\right|_{P'} .
\end{split}
\end{equation}
Here, $\{e_r^\mu,e_\phi^\mu\}$ 
is the transverse basis on the critical geodesic. While $\{E_r^\mu,E_\phi^\mu\}$ 
is the corresponding physical screen basis on the neighboring geodesic so this basis remain transverse to $k'^\mu$.

To the first order in the deviation, we 
rotate the bases with the same background angle $\chi_0=\chi_0(\lambda)$. Thus, this defines $\{q_1^\mu,q_2^\mu\}$ at $P$ and $\{Q_1^\mu,Q_2^\mu\}$ at $P'$. The polarization vectors then take the simpler form
\begin{align}
\left.f^\mu\right|_{P}
&=
\left.q_1^\mu\right|_{P}
+
C\left.k^\mu\right|_{P},
\\
\left.f^\mu\right|_{P'}
&=
\left.Q_1^\mu\right|_{P'}
+
\delta\chi\,
\left.Q_2^\mu\right|_{P'}
+
C'\left.k'^\mu\right|_{P'}
+
\mathcal{O}(\xi^2).
\end{align}
This common rotation aligns
$q_1^\mu$ with the transverse polarization on the critical
geodesic, while the neighboring polarization makes a small
angle $\delta\chi$ with $Q_1^\mu$.

Subtracting the two expressions and retaining terms through first order gives
\begin{equation}
\nabla_\xi f^\mu
=
\nabla_\xi q_1^\mu
+
\delta\chi\,q_2^\mu
+
\nabla_\xi(Ck^\mu),
\label{eq:first_variation_f}
\end{equation}
where $\nabla_\xi= \xi^\mu \nabla_\mu$ and it is the covariant derivative parallel to the geodesic deviation vector. Moreover, the parallel transport of the polarization vector gives
\begin{equation}
\delta\dot{\chi}
=
-\nabla_\xi
\left(
q_2\cdot\nabla_k q_1
\right).
\label{eq:first_order_chi_intermediate}
\end{equation}
(see \autoref{app:first_order_polarization} for the detailed covariant derivation).

Since at P $(q_1,q_2)$ differs from $\{e_r,e_\phi\}$ only by the rotation $\chi_0$,
\begin{equation}
q_2\cdot\nabla_kq_1
=
\dot{\chi}_0-\omega ,
\end{equation}
where
\begin{equation}
\omega
\equiv
e_r\cdot\nabla_k e_\phi
\end{equation}
is the local rotation rate of the transverse frame introduced in the previous section. The angle $\chi_0=\chi_0(\lambda)$ describes the polarization evolution along the critical geodesic and is extended to neighboring rays without dependence on the deviation parameter. Consequently up to first order,
\begin{equation}
\nabla_\xi\chi_0=0,
\qquad
\nabla_\xi\dot{\chi}_0=0.
\end{equation}
\autoref{eq:first_order_chi_intermediate} therefore reduces to
\begin{equation}
\delta\dot{\chi}
=
\nabla_\xi\omega
=
\xi^\mu\partial_\mu\omega .
\label{eq:first_order_polarization_precession}
\end{equation}

\autoref{eq:first_order_polarization_precession} provides a simple physical interpretation of the first-order correction. A photon displaced from the critical orbit experiences the same gravitational polarization-precession mechanism as the critical photon, but experience it at a slightly different location. The leading correction, $\Delta \chi_1$, therefore measures the variation of the local precession rate $\omega$ in the direction separating the two rays without assuming anything about the initial polarization vector. In other words, while the critical-orbit result probes $\omega$ directly on the photon orbit, the first-order correction probes its transverse gradient in the neighborhood of that orbit.

The physically relevant separation of neighboring null rays is their projection onto the two-dimensional 
screen transverse to the photon trajectory. A component of the deviation vector parallel to $k^\mu$ corresponds only to a displacement along the same null ray and does not represent a physical separation of the rays. For the critical orbit considered here, the screen is spanned by the radial and azimuthal transverse directions, and the physical deviation may therefore be represented as
\begin{equation}
\xi^\mu
=
\xi^r e_r^\mu+\xi^\phi e_\phi^\mu.
\end{equation}
which results in $\xi^\mu = (0,\delta r,0,\delta \phi)$.
Moreover, stationarity and axisymmetry for the near-critical rays considered here imply,
\begin{equation}
\delta\dot{\chi}
= \delta r\,\,
\left.
\partial_r\omega
\right|_{r_\gamma}.
\label{eq:radial_first_order_polarization}
\end{equation}

The first-order polarization correction quantifies the sensitivity of the
gravitational Faraday rotation to radial displacements from the critical
orbit. This extra angle
probes the local radial variation of the polarization-precession rate at $r_\gamma$. Because
the radial deviation scales as
\begin{equation}
\delta r_n=\delta r_0 e^{-\gamma n},
\end{equation}
the local first-order correction is exponentially suppressed with increasing
ring order. The polarization precession therefore rapidly approaches its
critical-orbit value in the large-$n$ limit. 

Spatial variations of the intrinsic polarization across the emitting region can also contribute to the polarization difference between the subsequent rings. However, this contribution is related to the separation of the corresponding rays at that region. As the ring order increases, these trajectories approach one another exponentially. Consequently, their associated emission locations get closer rapidly as well. Thus, in the large-$n$ limit, this effect becomes subdominant, as well (see \autoref{app:full_orbit_radial_correction} for more detail).

\section{Discussion}
\label{sec:discussion}

In the previous sections, for a point source in the stationary, axisymmetric, and integrable spacetimes, we explored the lensed images seen by a distant polar observer. We showed that the additional precession of the light’s polarization vector over one complete polar cycle approaches zero in the highly lensed limit. Thus, the gravitational Faraday rotations associated with the $n$th and $(n+2)$th images approach the same value. However, their positions on the observer’s screen differ by an azimuthal angle that approaches $\delta$. Accounting for this image rotation, their polarization angles measured relative to fixed screen axes consequently differ by $\delta$ modulo $\pi$. The dependence of $\delta$ on $F_\gamma/N_\gamma$ connects this relative image and polarization rotation to frame dragging near the critical photon orbit. Below, we examine its relation to frame dragging and rotational-energy extraction, discuss its separation from plasma-induced Faraday rotation, and propose observational tests using corresponding photon-ring images.

\subsection{Gravitational Faraday Rotation as a Probe of Frame Dragging}
\label{subsec:gfr-frame-dragging} 

The connection between gravitational Faraday rotation and the
propagation of polarized light through the field of a rotating
body has been recognized since the earliest studies of the
gravitational Faraday rotation
\citep{Skrotskii1957,Plebanski1960}.The metric in \autoref{eq:metric} allows us to examine this connection without selecting a particular alternative spacetime or expanding perturbatively about Kerr. Different observables constrain different combinations of its radial functions. For a polar observer, the shadow radius is $R_\infty=1/N'_\gamma$, while the radial Lyapunov exponent probes a combination involving $N\gamma$, $N'_\gamma$, and $N''_\gamma/B_\gamma^2$ \citep{Salehi2024}. The polarization observable considered here also depends on $F(r)$. Specifically, the limiting EVPA difference derived in \autoref{sec:polarization_precession} is
\begin{equation}
\Delta\Psi_{\rm crit}=\delta\pmod{\pi},
\,\,\,\,\,\,\,\,\,\,
\delta=
4a\left(
\frac{F_\gamma}{N_\gamma}
-\frac{N_\gamma}{r_\gamma}
\right)K(m_\gamma),
\end{equation}
where $m_\gamma=a^2/R_\infty^2$. Its dependence on $F_\gamma/N_\gamma$ provides access to the rotational sector of the geometry. This could be directly shown from the fact that 
\begin{equation}
\delta = \int_{t_P}^{t_P+T}
\Omega_{\rm ZAMO}[r_\gamma,\theta(t)],dt.
\end{equation}
(see \autoref{app:zamo-azimuthal-shift} for the detail of derivation). here $T$ is the time it takes for the zero angular momentum observer to circulate one full time around the central object. Thus, directly relates this observable to the frame dragging. Here, frame dragging refers specifically to this azimuthal dragging of ZAMOs.



The radial variation of this angular velocity enters the
polarization-transport equation directly. For the polar critical rays,
$k_\phi=0$ implies $k^\phi=\Omega_{\rm ZAMO}k^t$. Substituting this
relation and $g_{t\phi}=-\Omega_{\rm ZAMO}g_{\phi\phi}$ into
\autoref{eq:angle_evolution} gives
\begin{equation}
  \omega\equiv\frac{d\chi}{d\lambda}
  =\left.
  \frac{k^t}{2}
  \sqrt{\frac{g_{\phi\phi}}{g_{rr}}}
  \,\partial_r\Omega_{\rm ZAMO}
  \right|_{r_\gamma}.
  \label{eq:polarization-zamo-gradient}
\end{equation}
Thus, polarization precession is sensitive to how the angular velocity of ZAMOs varies between
neighboring radii. Integrating $\omega$ along the critical orbit relates
this variation of ZAMO frame dragging to the accumulated
polarization rotation which approaches zero in the critical limit.

The same metric function also determine the existence and location of
an ergoregion, providing a further connection to rotational-energy
extraction. For \autoref{eq:metric}, the norm of the stationary Killing
vector is
\begin{equation}
  g_{tt}
  =-\widetilde{\Sigma}
  \frac{N^2(r)-a^2F^2(r)\sin^2\theta}
  {\left[r-a^2F(r)\sin^2\theta\right]^2}.
\end{equation}
The outer boundary of the ergoregion is the stationary-limit surface,
$g_{tt}=0$, and therefore satisfies
\begin{equation}
  1-a^2\left(\frac{F(r)}{N(r)}\right)^2\sin^2\theta=0.
  \label{eq:ergosurface-condition}
\end{equation}
Thus, once $N(r)$ is specified, $F(r)$ determines the location and shape
of the ergosurface. Within the ergoregion, the stationary Killing vector
is spacelike, permitting particles on future-directed timelike
trajectories to have negative Killing energy, $E=-p_t<0$, and therefore opens up the possibility of the rotational
energy to be extracted through the Penrose process \citep{Penrose1969}.


These geometric properties are relevant to the Blandford--Znajek mechanism, in which electromagnetic fields supported by plasma currents transport negative Killing energy into the black hole, while an outward electromagnetic energy flux can power a relativistic jet \citep{Blandford1977}. Although the ergoregion permits negative-energy states, its presence alone does not guarantee extraction: the energy flux also depends on the rotation of the magnetic field relative to the black hole. For a regular, stationary, axisymmetric force-free magnetosphere,
energy extraction along a horizon-threading magnetic flux
surface requires $0<\Omega_F<\Omega_H$, where $\Omega_F$ is the field-line angular velocity and $\Omega_H>0$ is the $\Omega_{\rm ZAMO}$ in the horizon limit. In particular, the extracting flux along that surface vanishes when $\Omega_F=\Omega_H$, despite the continued presence of the ergoregion \citep{Znajek1977}. Moreover, the influence of
frame dragging also extends throughout the exterior.
The stream equation governing the poloidal magnetic-flux
distribution depends on the difference
$\Omega_F-\Omega_{\rm ZAMO}(r,\theta)$. The frame dragging
therefore enters the equations determining the magnetospheric structure. Constraints on the rotational geometry near the photon orbit can consequently provide input for models of electromagnetic energy extraction,
even without directly determining $\Omega_H $\citep{MacDonald1982}.
The dependence of the gravitational Faraday rotation on $F_\gamma/N_\gamma$ therefore provides information about the rotational sector of the geometry near the photon orbit. It consequently
provides an independent geometric probe for the processes of jet launching.

Since we use a general framework, this observable can be used to test a variety of alternative spacetimes. Several alternative spacetimes that are a subclass of the stationary, axisymmetric framework considered here are summarized in \citet{Salehi2024}. Most of them share the same function of $F(r)$ as the Kerr spacetime, and differences in their predicted gravitational Faraday rotation therefore need not arise from $F(r)$ itself. Nevertheless, identical $F(r)$ does not imply identical $\delta$, since variations in $N(r)$ shift the critical photon radius $r_\gamma$. This changes the values of $F_\gamma$. Consequently, the gravitational Faraday rotation still can distinguish between these specific alternative geometries even with the same function of $F(r)$.

\subsection{Observational Prospects and Challenges}
\label{subsec:observational_prospects}

\subsubsection{Separating Geometric and Plasma-Induced Polarization Rotation}

The polarization measured from a photon ring contains contributions from the intrinsic polarization of the emitting plasma, 
Faraday rotation produced by magnetized plasma, and the gravitational polarization rotation considered in this work. However, these contributions differ in their wavelength dependence and image order. Therefore, in principle it is possible to separate them observationally.

Detecting the direct image's EVPA provides a baseline for the intrinsic polarization and the Faraday rotation accumulated on the ray's path to the observer. We denote the polarization angle of the primary image by $\Psi_{n=0}(\lambda)$. Higher-order photon rings undergo additional rotation around the central object and therefore, they experience extra plasma-induced and gravitational polarization rotation. The additional plasma Faraday rotation is related to the wavelength of the ray as $\lambda^2$ \citep{Faraday1846,Burn1966}. Therefore, the EVPA of the $n$th ring can be modeled as,
\begin{multline}
\Psi_n(\lambda)
=
\Psi_{n=0}(\lambda)
+
\left(n\,{\rm RM}_{\rm near}+ {\rm RM}_{\rm far}\right)\lambda^2\\
+
\frac{n}{2}\Delta\Psi_{\rm crit}
+
\mathcal{O}(e^{-\gamma n}),
\label{eq:observational-evpa-model}
\end{multline}
where ${\rm RM}_{\rm near}$ is the Faraday rotation measure associated with a half-orbit through the near-horizon plasma, 
${\rm RM}_{\rm far}$ is the Faraday rotation measure due to large-scale plasma distribution, and
$\Delta\Psi_{\rm crit}$ is the achromatic gravitational rotation accumulated over one complete critical orbit. Finally the last term represents the finite-order corrections, including spatial variations of the intrinsic source polarization, which become subdominant in the high-order limit as we discussed in \autoref{sec:near-critical-polarization}.

By taking the difference between the $n$th and $(n+2)$th, the complexity of the different parities would be removed and gives
\begin{equation}
\Psi_{n+2}(\lambda)-\Psi_n(\lambda)
=
2\,{\rm RM}_{\rm near}\lambda^2
+
\Delta\Psi_{\rm crit}
+
\mathcal{O}(e^{-\gamma n}).
\label{eq:observational-same-parity-difference}
\end{equation}
Therefore, measuring this quantity in multiple wavelengths  separates the two contributions through their wavelength dependence. The coefficient of $\lambda^2$ measures the additional plasma Faraday rotation, while the wavelength-independent term gives the gravitational contribution derived in \autoref{eq:critical-polarization-rotation}.

A possible observational strategy would be therefore to first detect the polarization angle of the primary image to derive the $\Psi_{n=0}(\lambda)$ which could be used as a baseline. Then explore the higher-order rings which can then determine the additional wavelength-dependent rotation associated with propagation near the photon orbit. Finally, fitting the remaining ring-order-dependent but achromatic part of the EVPA which provides an estimate of $\Delta\Psi_{\rm crit}$.

Once the wavelength-dependent rotation has been removed,
the corrected polarization maps can also be used to estimate
the azimuthal displacement $\delta$. In the high-order limit,
$\Delta\chi_{\rm crit}=0$ implies that the polarization
vectors at corresponding points in the $n$th and $(n+2)$th
rings make the same angle with their local radial directions.
We can therefore rotate the $(n+2)$th map on the sky,
carrying its polarization vectors with it, until its
polarization pattern aligns with that of the $n$th ring.
The best-fit rotation is $-\delta$ in our convention,
allowing us to infer $\delta$ from the alignment.

\subsubsection{Comparing Adjacent Photon rings}

For an equatorial source viewed by a distant polar observer,
the rays forming the $n$th and $(n+1)$th images leave the
source with opposite signs of $k^\theta$. In the highly
lensed limit, their trajectories differ by an additional
half-cycle near the critical photon orbit. By equatorial
reflection symmetry, the regular azimuthal advance over
this half-cycle is $\delta/2$. Including the azimuthal
coordinate shift of $\pi$ at the pole, the separation of
the images on the screen approaches
\begin{equation}
\psi_{n+1}-\psi_n
\longrightarrow \pi+\frac{\delta}{2}\pmod{2\pi}.
\end{equation}

To compare the polarization at the two ends of the extra
half-cycle, let $P$ be the initial equatorial crossing and
$T$ the next equatorial crossing. We follow the continuous
transverse frame $\{E_1,E_2\}$ from $P$ to $T$. The net rotation
relative to this frame vanishes, so the polarization has
the same signed angle at both crossings,
\begin{equation}
\widetilde\chi_T=\widetilde\chi_P\pmod{\pi}.
\end{equation}

We now bring the endpoint frames together using the
stationary and axial isometries. Let $\mathcal{A}$ undo the
elapsed coordinate time and the azimuthal advance
$\pi+\delta/2$, mapping $T$ back to $P$. The first screen
vector agrees with its initial orientation, while the
second is reversed,
\begin{equation}
\mathcal{A}_*E_{1,T}=E_{1,P},
\qquad
\mathcal{A}_*E_{2,T}=-E_{2,P}.
\end{equation}
Thus, when expressed in the common basis
$\{E_{1,P},E_{2,P}\}$, the polarization at $P$ has angle
$\widetilde\chi_P$ and the aligned polarization from $T$ has
angle $-\widetilde\chi_P$. Their difference in this common
frame is therefore $-2\widetilde\chi_P$ modulo $\pi$.

To apply this comparison to two images, we assume that
the emitted polarization is approximately symmetric under
equatorial reflection, so the two emission directions
give equal initial polarization angles when referred to
the same equatorial transverse axes. In the critical
limit, the outgoing portions of the two rays are then
related by the same time translation and axial rotation.
Let $\chi_n$ denote the angle of the $n$th image's
polarization relative to the reference frame obtained by
parallel transporting $\{E_{1,P},E_{2,P}\}$ along its
outgoing ray. The EVPA difference relative to fixed screen
axes combines the azimuthal displacement with the
polarization difference in the aligned frames,
\begin{equation}
\Psi_{n+1}-\Psi_n
\simeq \frac{\delta}{2}-2\chi_n\pmod{\pi}.
\end{equation}
A second half-cycle restores the orientation of the
second screen vector. This recovers the same-parity
result $\Psi_{n+2}-\Psi_n\to\delta\pmod{\pi}$.
\begin{figure}[ht]
\centering
\includegraphics[width=\columnwidth]
{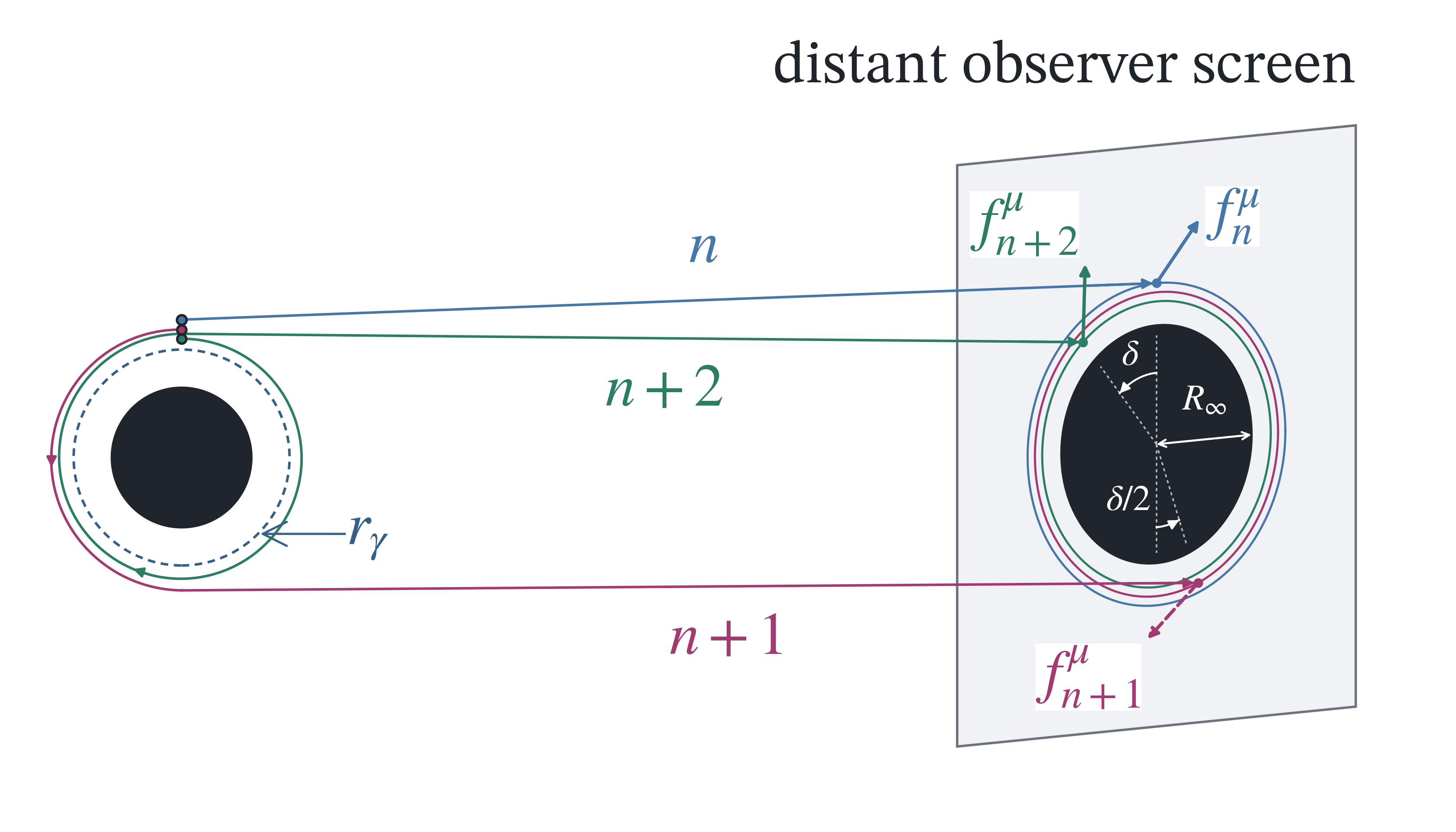}
\caption{Schematic of the final near-critical portions of the photon
trajectories associated with the $n$, $(n+1)$, and $(n+2)$ rings. The dashed
curve denotes the critical photon orbit $r_\gamma$, and the black region on
the observer's screen represents the black-hole shadow, whose boundary is
located at $R_\infty$. The colored arrows show the polarization vectors at
the corresponding arrival points. The $n$ and $n+2$ rings arrive on the
same side of the screen, whereas the $n+1$ ring arrives on the opposite
side. Earlier portions of the trajectories are omitted, and the trajectory
and ring separations are exaggerated for visual clarity.}
\label{Fig:distant_screen_ring_polarization}
\end{figure}

\subsection{Extension to General Circular, Stationary, and Axisymmetric Spacetimes}
\label{subsec:general-spherical-orbits}

Consider a circular, stationary, and axisymmetric spacetime admitting
a null geodesic confined to a timelike hypersurface $r=r_\gamma$, with
polar motion between two turning angles $\theta_1$ and $\theta_2$.
We show that the net rotation of the polarization relative to
the local transverse frame vanishes over a complete polar
cycle.\footnote{The cancellation depends only on the geometry along
the orbit and the reflection symmetry relating its two polar
legs. It therefore applies even when the spatial cross-section
of the constant-$r$ hypersurface is not a complete two-sphere.
For example, one or both polar caps may be absent, provided the
entire polar cycle lies in the remaining smooth region.} The unit normal to the hypersurface,
\begin{equation}
E_1=e_r,
\end{equation}
is transverse to the photon momentum because
$k\cdot\nabla e_r=\dot r=0$.

Let $u$ be the four-velocity of the local zero-angular-momentum
observer, $e_\phi$ the unit azimuthal vector in that
observer's frame, and $e_\theta$ the unit meridional vector
tangent to $r=r_\gamma$ and oriented toward increasing $\theta$.
Since the radial component of $k$ vanishes, we can write
\begin{equation}
k=\mathcal{E}\left(u+v_\theta e_\theta+v_\phi e_\phi\right),
\qquad
v_\theta^2+v_\phi^2=1,
\end{equation}
where $\mathcal{E}=-k\cdot u$ is the photon energy measured by
the ZAMO. The second unit screen vector can then be chosen as
\begin{equation}
E_2=v_\theta e_\phi-v_\phi e_\theta.
\end{equation}
At a turning point away from the axis, $v_\theta=0$ and $E_2$
is purely meridional, so the screen basis remains regular.
For an axis-crossing polar orbit, $v_\phi=0$ away from the
axis, and $E_2=\operatorname{sgn}(v_\theta)e_\phi$ agrees,
up to an overall sign, with the second vector of the continuous
frame in \autoref{eq:critical-continuous-frame}.

\begin{figure}[t]
    \centering
    \includegraphics[width=\columnwidth]{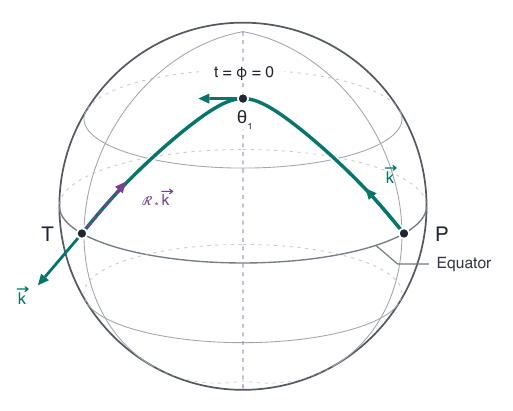}
    \caption{Northern excursion of a spherical photon orbit on
    $r=r_\gamma$. The photon travels from the equatorial crossing
    $P$ to the turning angle $\theta_1$ and then returns to the
    equator at $T$. The origins of $t$ and $\phi$ are chosen at
    the turning event. The reflection $\mathcal{R}$ maps $P$ to
    $T$. The arrows show the spatial projections of the
    future-directed photon tangents (green) and of the reflected
    tangent $\mathcal{R}_*k_P$ at $T$ (purple dashed).
    The latter points opposite to $k_T$.}
    \label{fig:spherical-polar-reflection}
\end{figure}

\autoref{fig:spherical-polar-reflection} shows the northern
excursion of an equator-crossing orbit. The photon leaves the
equator at $P$ with $k^\theta=\dot\theta<0$, reaches the
turning angle $\theta_1$, and returns to the equator at $T$
with $\dot\theta>0$. Therefore,
$P$ and $T$ are separated by half a polar cycle. We choose
the coordinate origins so that $t=\phi=0$ at the turning
event at $\theta_1$.

Circularity gives the reflection isometry
\begin{equation}
\mathcal{R}:(t,r,\theta,\phi)\mapsto(-t,r,\theta,-\phi).
\end{equation}
Its pushforward $\mathcal{R}_*$ maps tangent vectors to the
reflected event, reversing their $t$ and $\phi$ components
and preserving their $r$ and $\theta$ components. At the
off-axis turning event, $\mathcal{R}$ fixes the event and
$k^r=k^\theta=0$. Hence $\mathcal{R}_*$ maps the tangent
there to its negative. Choosing the affine parameter
$\lambda=0$ at that event, the reflected and affine-reversed
curve $\mathcal{R}[\gamma(-\lambda)]$ has the same initial
event and tangent as $\gamma(\lambda)$.
Therefore, gives
\begin{equation}
\mathcal{R}[\gamma(-\lambda)]=\gamma(\lambda).
\end{equation}
Thus $\mathcal{R}$ pairs the two legs at each latitude.
In particular, $\mathcal{R}(P)=T$ in the configuration shown
in \autoref{fig:spherical-polar-reflection}.

Let $k_-$ and $k_+$ denote the future-directed tangents on the
decreasing- and increasing-$\theta$ legs, respectively. At a
given latitude, the two tangents have the same $k^t$, $k^\phi$,
and $v\equiv|k^\theta|=|\dot\theta|$. In the coordinate order
$(t,r,\theta,\phi)$,
\begin{align}
k_- &= (k^t,0,-v,k^\phi),\\
\mathcal{R}_*k_- &= (-k^t,0,-v,-k^\phi),\\
k_+=-\mathcal{R}_*k_- &= (k^t,0,+v,k^\phi).
\end{align}
The reflected tangent $\mathcal{R}_*k_-$ is past-directed.
Reversing the affine parameter makes the tangent
future-directed and reverses the polar motion, producing
$k_+$ on the other leg.

The reflection preserves $E_1$ and $e_\theta$ and reverses
$e_\phi$. Passing from $k_-$ to $k_+$ reverses $v_\theta$
and preserves $v_\phi$. Thus, with the velocity components
on the right-hand side evaluated on the decreasing-$\theta$
leg and the basis vectors evaluated at the reflected event,
\begin{equation}
E_2(k_+)=-v_\theta e_\phi-v_\phi e_\theta
        =\mathcal{R}_*E_2(k_-).
\end{equation}
The same pushforward relation holds for $E_1$. Because
$\mathcal{R}$ preserves the metric and the Levi-Civita
connection, the minus sign from affine reversal enters
through the derivative along $k_+$. The screen rotation rates
on the two legs therefore satisfy
\begin{align}
\omega_{\rm c}^{+}(\theta)
&=E_1(k_+)\cdot\nabla_{k_+}E_2(k_+) \nonumber\\
&=-E_1(k_-)\cdot\nabla_{k_-}E_2(k_-) \nonumber\\
&=-\omega_{\rm c}^{-}(\theta).
\end{align}

The two legs traverse each latitude at the same absolute
polar speed. For the northern excursion shown in the figure,
their contributions cancel:
\begin{align}
\Delta\chi_{P\to T}
&=\int_{\pi/2}^{\theta_1}
  \frac{\omega_{\rm c}^{-}(\theta)}{-|\dot\theta|}\,d\theta
  \nonumber\\
&\quad+\int_{\theta_1}^{\pi/2}
  \frac{\omega_{\rm c}^{+}(\theta)}{|\dot\theta|}\,d\theta
=0.
\end{align}
Over one complete polar cycle, each latitude between
$\theta_1$ and $\theta_2$ is traversed once on each leg, giving
\begin{equation}
\Delta\chi_{\rm crit}
=\int_{\theta_1}^{\theta_2}
 \frac{\omega_{\rm c}^{-}(\theta)+\omega_{\rm c}^{+}(\theta)}
      {|\dot\theta|}\,d\theta
=0.
\end{equation}
After a complete cycle, the photon returns to its initial
latitude and polar direction. The endpoint screens are
identified by the time and azimuthal translations that undo
the advances $\Delta t$ and $\Delta\phi$. The cancellation
follows from the reflection symmetry and the existence of
the spherical orbit, and therefore applies beyond the
separable metric family considered here.
\section{Conclusions}
\label{sec:conclusions}

In this work, we have shown that the gravitational Faraday rotation between multiple photon rings probes the rotational structure of the spacetime near the unstable photon orbit. We derived this result for a broad class of stationary, axisymmetric, and integrable spacetimes described by the four radial functions $N(r)$, $B(r)$, $F(r)$, and $f(r)$. For a polar observer, the rays forming the $n$th and $(n+2)$th rings differ, at large $n$, by one additional complete cycle near the unstable photon orbit at $r_\gamma$. The additional rotation relative to a continuous local transverse frame vanishes, while their EVPA difference measured relative to fixed screen axes approaches their azimuthal separation $\delta$, modulo $\pi$.


Additionally, we derived the leading radial correction for rays that pass close to, but not exactly at, the critical orbit. This correction is determined by the variation of the local polarization-precession rate in the direction of the separation between neighboring rays, $\delta\dot{\chi}$ $=\delta r \,\partial_r \omega$. For the stationary and axisymmetric configuration considered here, we evaluate the contribution from the radial separation. Because the radial displacement of near-critical rays from the critical orbit decreases exponentially with ring order this correction is likewise exponentially suppressed.

Our zeroth order result, $\Delta\Psi_{\rm crit}=\delta\pmod{\pi}$, shows that the critical observed EVPA difference depends explicitly on the spin and on the combination $F_\gamma/N_\gamma$ evaluated at the critical photon radius. The function $F(r)$ enters the characteristic rotation rate in the $t$-$\phi$ plane and thus encodes aspects of the spacetime's rotational structure. The appearance of $F_\gamma/N_\gamma$ in the critical EVPA difference makes this observable sensitive to the rotational geometry near the photon orbit. Gravitational Faraday rotation consequently probes a sector of the geometry that is not accessible through the polar shadow size, time delay or the Lyapunov exponent alone.


These results extend the nonparametric and nonperturbative characterization of photon-ring observables developed in our previous work. For a polar observer, the shadow radius constrains $N'_\gamma$, while the Lyapunov exponent probes a combination of $N_\gamma$, $N'_\gamma$, and $N''_\gamma/B_\gamma^2$. The time delay provides information about the shadow size and spin, and the azimuthal displacement probes $F_\gamma/N_\gamma$. Photon-ring polarization provides a complementary measurement of the same geometric combination probed by the azimuthal displacement. Joint measurements of these observables could therefore constrain several independent aspects of the spacetime geometry and distinguish geometries that produce similar shadow sizes or photon-ring radii.

Because $F(r)$ governs the frame-dragging and and, together with $N(r)$ determines ergoregion in this metric family, a measurement of gravitational Faraday rotation would provide a constraint on the rotational geometry near the photon orbit. 
These geometric features are central to Penrose-type extraction of a compact object’s rotational energy.
In astrophysical settings, the Blandford--Znajek mechanism, it would constrain the gravitational background within which these processes operate.
Therefore, it offers new insight into the launching of relativistic jets in galactic nuclei. 

Observationally isolating the gravitational contribution requires separating it from the intrinsic source polarization and plasma-induced Faraday rotation. The intrinsic source polarization can be derived using the primary image's EVPA, which provides a baseline for the intrinsic polarization. Additionally, multi-frequency measurements of higher-order rings can also constrain the additional near-orbit plasma contribution. This is due to the fact that this contribution to the Faraday rotation is dependent to the wavelength as $\lambda^2$. Consequently, the remaining wavelength-independent EVPA difference approaches $\Delta\Psi_{\rm crit}=\delta\pmod{\pi}$ at high order. Thus, in principle the distinct dependence on wavelength and ring order provide a strategy for isolating the gravitational signal.

We also showed that the net local polarization rotation over a
complete polar cycle vanishes, $\Delta\chi_{\rm crit}=0$, for a
null geodesic confined to a timelike hypersurface $r=r_\gamma$ and
oscillating between two polar turning points in a circular,
stationary, and axisymmetric spacetime. The reflection symmetry
relates the two legs of the polar motion, whose contributions to
the rotation are equal and opposite. The cancellation therefore
extends to nonseparable metrics beyond the four-function family
considered here. It also holds when the spatial cross-section of
the constant-$r$ hypersurface is not a complete two-sphere,
provided the full polar cycle lies in a smooth region where the
reflection symmetry applies.

\begingroup
\let\internallinenumbers\relax
\begin{acknowledgments}
\section*{Acknowledgments}

The Perimeter Institute for Theoretical Physics partially supported this work. Funding for research at the institute is provided by the Department of Innovation, Science and Economic Development Canada, and the Ministry of Economic Development, Job Creation and Trade of Ontario, both of which are branches of the Government of Canada.  Additionally, A.E.B. receives further financial support for this research through a Discovery Grant from the Natural Sciences and Engineering Research Council of Canada. We acknowledge the use of the AI tool Astra 6.3 to help revise
the manuscript for clarity and to cross-check selected analytical
calculations. We verified these calculations independently of
Astra 6.3 and take full responsibility for the scientific content
of this work.

\end{acknowledgments}
\endgroup

\newpage

\appendix

\section{Covariant Derivation of the First-Order Polarization Correction}
\label{app:first_order_polarization}

This Appendix provides the covariant derivation of
~\autoref{eq:first_order_chi_intermediate}. Starting from
~\autoref{eq:first_variation_f},
\begin{equation}
\nabla_\xi f^\mu
=
\nabla_\xi q_1^\mu
+
\delta\chi\,q_2^\mu
+
\nabla_\xi(Ck^\mu),
\label{eq:app_first_variation}
\end{equation}
and applying $\nabla_k$ gives
\begin{align}
\nabla_k\nabla_\xi f^\mu
={}&
\nabla_k\nabla_\xi q_1^\mu
+
\delta\dot{\chi}\,q_2^\mu
+
\delta\chi\,\nabla_k q_2^\mu
\nonumber\\
&+
\nabla_k\nabla_\xi(Ck^\mu),
\label{eq:app_k_variation}
\end{align}
where
\begin{equation}
\delta\dot{\chi}\equiv\nabla_k(\delta\chi).
\end{equation}

The neighboring rays are taken to form a smooth two-parameter
geodesic family $x^\mu(\lambda,\epsilon)$, with
\begin{equation}
k^\mu=\frac{\partial x^\mu}{\partial\lambda},
\qquad
\xi^\mu=\frac{\partial x^\mu}{\partial\epsilon},
\end{equation}
such that
\begin{equation}
[k,\xi]=0,
\label{eq:app_commuting_fields}
\end{equation}
where $[A,B]$ represents the Lie bracket between the two arbitrary tensor of $A$ and $B$.
The parameter $\lambda$ is affine along each ray, so that
$\nabla_k k^\mu=0$.

For any vector $A^\mu$, ~\autoref{eq:app_commuting_fields} allows the
covariant derivatives to be interchanged according to
\begin{equation}
\nabla_k\nabla_\xi A^\mu
=
\nabla_\xi\nabla_k A^\mu
+
R^\mu{}_{\nu\alpha\beta}
k^\alpha\xi^\beta A^\nu ,
\label{eq:app_commutator}
\end{equation}
where the sign follows the Riemann-tensor convention adopted here.
Applying ~\autoref{eq:app_commutator} to the first, second, and last
terms of ~\autoref{eq:app_k_variation}, and using
$\nabla_k f^\mu=0$, gives
\begin{align}
R^\mu{}_{\nu\alpha\beta}
k^\alpha\xi^\beta f^\nu
={}&
\nabla_\xi\nabla_k q_1^\mu
+
R^\mu{}_{\nu\alpha\beta}
k^\alpha\xi^\beta q_1^\nu
\nonumber\\
&+
\delta\dot{\chi}\,q_2^\mu
+
\delta\chi\,\nabla_k q_2^\mu
\nonumber\\
&+
\nabla_\xi\nabla_k(Ck^\mu)
+
R^\mu{}_{\nu\alpha\beta}
k^\alpha\xi^\beta Ck^\nu .
\label{eq:app_curvature_terms}
\end{align}

Since
\begin{equation}
f^\mu=q_1^\mu+Ck^\mu
\end{equation}
on the background geodesic, the curvature terms on the two sides of
~\autoref{eq:app_curvature_terms} cancel identically. 

The polarization vector is defined up to the null-gauge freedom
\begin{equation}
    f^\mu \rightarrow f^\mu + C k^\mu .
\end{equation}
For the transformed polarization vector to satisfy the same parallel-transport
equation, the additional term must itself be parallel transported,
\begin{equation}
    \nabla_k(Ck^\mu)=0.
\end{equation}
Since $k^\mu$ is the tangent to an affinely parametrized null geodesic,
$\nabla_k k^\mu=0$, and therefore
\begin{equation}
    \nabla_k(Ck^\mu)
    =
    (\nabla_k C)k^\mu.
\end{equation}
Thus, the residual gauge freedom requires $C$ to be constant along each
geodesic,
\begin{equation}
    \nabla_k C=0.
\end{equation}
Consequently, $\nabla_k(Ck^\mu)=0$ throughout the geodesic family, and
hence
\begin{equation}
    \nabla_\xi\nabla_k(Ck^\mu)=0.
\end{equation}
Equation~\autoref{eq:app_curvature_terms} consequently reduces to
\begin{equation}
0
=
\nabla_\xi\nabla_k q_1^\mu
+
\delta\dot{\chi}\,q_2^\mu
+
\delta\chi\,\nabla_k q_2^\mu .
\label{eq:app_reduced_transport}
\end{equation}

Contracting with $q_{2\mu}$ and using
$q_2\cdot q_2=1$ gives
\begin{equation}
\delta\dot{\chi}
=
-q_2\cdot\nabla_\xi\nabla_k q_1
-
\delta\chi\,
q_2\cdot\nabla_k q_2 .
\end{equation}
Normalization of $q_2^\mu$ implies
\begin{equation}
q_2\cdot\nabla_kq_2
=
\frac{1}{2}\nabla_k(q_2\cdot q_2)
=
0,
\end{equation}
and hence
\begin{equation}
\delta\dot{\chi}
=
-q_2\cdot\nabla_\xi\nabla_k q_1.
\label{eq:app_delta_chi}
\end{equation}

Finally, on the critical geodesic,
$f^\mu=q_1^\mu+Ck^\mu$. Since both $f^\mu$ and $Ck^\mu$ are
parallel transported,
\begin{equation}
\nabla_k q_1^\mu=0.
\end{equation}
The product rule therefore gives
\begin{align}
q_2\cdot\nabla_\xi\nabla_kq_1
&=
\nabla_\xi
\left(q_2\cdot\nabla_kq_1\right)
-
(\nabla_\xi q_2)\cdot\nabla_kq_1
\nonumber\\
&=
\nabla_\xi
\left(q_2\cdot\nabla_kq_1\right).
\end{align}
Substitution into ~\autoref{eq:app_delta_chi} yields
\begin{equation}
\delta\dot{\chi}
=
-\nabla_\xi
\left(q_2\cdot\nabla_kq_1\right),
\end{equation}
which is ~\autoref{eq:first_order_chi_intermediate}.

\section{Radial First-Order Polarization Correction over a Full Polar Orbit}
\label{app:full_orbit_radial_correction}

We evaluate the radial first-order contribution to the polarization-angle
change over one complete polar cycle of the critical orbit. The initial
point $P$ lies at the equator, with the photon moving northward, and $P'$
is the next equatorial crossing with the same polar direction after a
complete cycle. The affine endpoints $\lambda_P$ and $\lambda_{P'}$ are held
fixed in the variation. The quantity calculated here is
\begin{equation}
\Delta\chi_1
=\int_{\lambda_P}^{\lambda_{P'}}
s(\lambda)\,\delta r(\lambda)
\left.\partial_r\omega\right|_{r_\gamma,\,\theta=\theta_\gamma(\lambda)}
\,d\lambda .
\label{eq:fo:starting_integral}
\end{equation}
Here $\omega=e_r\cdot\nabla_k e_\phi$ is the local rate in the coordinate
patch away from a pole. The sign $s$ makes the transverse frame
$\{e_r,s e_\phi\}$ continuous through the pole crossings. All phases,
frame-transition locations, and integration measures in
Eq.~\eqref{eq:fo:starting_integral} refer to the background critical orbit.

\subsection{Radial evolution}

We use the parameter $\tau$ defined by
\begin{equation}
d\tau \equiv\frac{d\lambda}{\widetilde\Sigma},
\label{eq:fo:tau_definition}
\end{equation}
For $E=1$ and $L_z=0$, the radial equation is
\begin{equation}
\left(\frac{dr}{d\tau}\right)^2
=\frac{r^4}{B^2(r)}
\left[1-\frac{(Q+a^2)N^2(r)}{r^2}\right].
\label{eq:fo:radial_equation}
\end{equation}
For the growing mode at the critical constants,
\begin{equation}
Q_\gamma+a^2=R_\infty^2,
\qquad
R_\infty=\frac{r_\gamma}{N_\gamma},
\qquad
r_\gamma N'_\gamma=N_\gamma.
\label{eq:fo:critical_relations}
\end{equation}
Writing $r=r_\gamma+\delta r$ and expanding
Eq.~\eqref{eq:fo:radial_equation} gives, at leading order,
\begin{equation}
\left(\frac{d\delta r}{d\tau}\right)^2
=\kappa^2\delta r^2,
\qquad
\kappa^2
=-\frac{r_\gamma^4N''_\gamma}{B_\gamma^2N_\gamma}.
\label{eq:fo:kappa}
\end{equation}
We take $\kappa>0$ for the unstable orbit and select the outgoing growing
branch. Its linear radial displacement is
\begin{equation}
\boxed{\delta r(\tau)=\delta r_0
\exp\!\left[\kappa(\tau-\tau_0)\right],}
\qquad \tau_0=\tau(P).
\label{eq:fo:radial_solution}
\end{equation}
Thus $\delta r_0$ is the initial equatorial displacement on this branch. This is
the growing-mode form of the radial instability discussed in
Eqs.~(19)--(25) of \citep{Salehi2024}.

\subsection{Polar phase and the four legs}

The polar velocity at $r_\gamma$ with respect to the affine parameter of $\tau$ is,
\begin{equation}
\frac{d\theta}{d\tau}=\pm\sqrt{\Theta_\gamma(\theta)}.
\label{eq:fo:angular_equation}
\end{equation}
Therefore, on the first leg $d\theta/d\tau<0$, 
\begin{equation}
\tau(\theta)-\tau_0
=-\int_{\pi/2}^\theta
\frac{d\vartheta}{\sqrt{\Theta_\gamma(\vartheta)}}
=\frac{K(m)-K(\theta\mid m)}{R_\infty},
\label{eq:fo:first_leg_phase}
\end{equation}
where $K(\theta\mid m)$ is the incomplete elliptic integral of the first
kind, and $m=\frac{a^2}{R_\infty^2}$.

The four legs are listed below. In the final column, $\theta$ denotes the
common northern-quadrant angle $0\leq\theta\leq\pi/2$; on either southern
leg it is the reflection $\pi-\theta_{\rm actual}$. For compactness we
write $K=K(m)$ and $K_\theta=K(\theta\mid m)$ in this table.
\begin{center}
\begin{tabular}{@{}lccc@{}}
\toprule
Leg & $\operatorname{sgn}(\dot\theta)$ & $s$ & $R_\infty(\tau-\tau_0)$\\
\midrule
Equator $\to$ north pole & $-$ & $+1$ & $K-K_\theta$\\
North pole $\to$ equator & $+$ & $-1$ & $K+K_\theta$\\
Equator $\to$ south pole & $+$ & $-1$ & $3K-K_\theta$\\
South pole $\to$ equator & $-$ & $+1$ & $3K+K_\theta$\\
\bottomrule
\end{tabular}
\end{center}
It follows that the displacements at equivalent polar positions on the
four legs are
\begin{align}
\delta r_1(\theta)
&=\delta r_0 e^{(\kappa/R_\infty)[K(m)-K(\theta\mid m)]},
\nonumber\\
\delta r_2(\theta)
&=\delta r_0 e^{(\kappa/R_\infty)[K(m)+K(\theta\mid m)]},
\nonumber\\
\delta r_3(\theta)
&=\delta r_0 e^{(\kappa/R_\infty)[3K(m)-K(\theta\mid m)]},
\nonumber\\
\delta r_4(\theta)
&=\delta r_0 e^{(\kappa/R_\infty)[3K(m)+K(\theta\mid m)]}.
\label{eq:fo:four_displacements}
\end{align}

\subsection{Full-orbit integral}

To change variables in Eq.~\eqref{eq:fo:starting_integral}, each leg must
retain both its frame sign $s$ and its signed 
$d\lambda/d\theta=1/\dot\theta_\gamma$. For example, the first leg gives
\begin{equation}
I_1
=\int_{\pi/2}^{0}
\delta r_1(\theta)\,
\left(\frac{-\partial_r\omega}
{v}\right)\,d\theta
=\int_0^{\pi/2}
\left(\frac{\partial_r\omega}
{v}\right)\,\delta r_1(\theta)\,d\theta.
\label{eq:fo:first_leg_integral}
\end{equation}
The patchwise rate and the background measure are invariant under
$\theta\mapsto\pi-\theta$. Reversing decreasing angular limits and
reflecting the southern legs into the northern quadrant therefore gives
\begin{equation}
\begin{split}
\Delta\chi_1
=\int_0^{\pi/2}
&\left(\frac{\partial_r\omega}
{v}\right)\\
&\times[\delta r_1(\theta)-\delta r_2(\theta)
-\delta r_3(\theta)+\delta r_4(\theta)]\,d\theta.
\end{split}
\label{eq:fo:four_leg_integral}
\end{equation}
Substituting Eq.~\eqref{eq:fo:four_displacements}, the signed radial
combination simplifies to
\begin{equation}
\begin{split}
\delta r_1-\delta r_2-\delta r_3+\delta r_4
={}&4\delta r_0
e^{2\kappa K(m)/R_\infty}
\sinh\!\left[\frac{\kappa K(m)}{R_\infty}\right]\\
&\times\sinh\!\left[\frac{\kappa K(\theta\mid m)}{R_\infty}\right].
\end{split}
\label{eq:fo:signed_combination}
\end{equation}
The desired full-orbit radial correction by utilizing the Lyapunov exponent
\begin{equation}
\gamma=\frac{2\kappa K(m)}{R_\infty},
\label{eq:fo:gamma}
\end{equation}
the full-orbit radial correction becomes
\begin{equation}
\begin{aligned}
\Delta\chi_1
={}&4\delta r_0e^\gamma\sinh(\gamma/2)
\\
&\times\int_0^{\pi/2}
\frac{\left.\partial_r\omega\right|_{r_\gamma}}
{v_\gamma(\theta)}
\sinh\!\left[
\frac{\gamma K(\theta\mid m)}{2K(m)}
\right]d\theta .
\end{aligned}
\label{eq:fo:full_orbit_gamma}
\end{equation}
Although the background coefficients agree at reflected polar
positions, the radial displacement differs on each legs.
Consequently, the cancellation of the critical-orbit rotation does
not force this first-order radial contribution to vanish.
For a fixed background orbit, the correction is linear in
$\delta r_0$. 

The first-order polarization correction can be evaluated for any spacetime within the metric class considered here by substituting its corresponding functions $N(r)$, $B(r)$, $F(r)$, and $f(r)$ into Equation~\eqref{eq:fo:full_orbit_gamma}. The initial radial displacement decreases with increasing ring order, $\delta r_0^{(n)}\propto e^{-\gamma n}$, and the correction inherits this suppression through its linear dependence on $\delta r_0$. To illustrate its magnitude, we consider Kerr spacetime with $a/M=0.5$, for which numerical evaluation gives $\Delta\chi_1\simeq48.81\,(\delta r_0/M)$ radians. Taking $\delta r_0\simeq10^{-4}M$ as an illustrative initial displacement, we obtain $\Delta\chi_1\simeq4.9\times10^{-3}$ radians, or approximately $0.28^\circ$, over one complete polar cycle. 

\section{Azimuthal Advance and the ZAMO Angular Velocity}
\label{app:zamo-azimuthal-shift}

For the metric in \autoref{eq:metric}, the angular velocity of zero-angular-momentum observers, $L_z=k_\phi=0$ satisfies the following angular-velocity relation,
\begin{equation}
\Omega_{\rm ZAMO}
=-\frac{g_{t\phi}}{g_{\phi\phi}}
=
\frac{a[rF(r)-N^2(r)]}
{r^2-a^2N^2(r)\sin^2\theta}.
\end{equation}
which is famously known as the ZAMO observer's angular velocity.
Along the critical polar orbit, the temporal and polar geodesic equations give
\begin{align}
\widetilde\Sigma_\gamma\dot t
&=R_\infty^2-a^2\sin^2\theta,
\\
\widetilde\Sigma_\gamma|\dot\theta|
&=\sqrt{R_\infty^2-a^2\sin^2\theta},
\end{align}
where $R_\infty=r_\gamma/N_\gamma$. Hence,
\begin{equation}
\Omega_{\rm ZAMO}(r_\gamma,\theta)
\frac{\dot t}{|\dot\theta|}
=
\frac{a(r_\gamma F_\gamma/N_\gamma^2-1)}
{\sqrt{R_\infty^2-a^2\sin^2\theta}}.
\end{equation}
\\
The four quarter-cycles contribute equally, so
\begin{align}
\int_{t_P}^{t_P+T}\Omega_{\rm ZAMO}\,dt
&=
4\int_0^{\pi/2}
\Omega_{\rm ZAMO}
\frac{\dot t}{|\dot\theta|}\,d\theta
\nonumber\\
&=
\frac{4a}{R_\infty}
\left(\frac{r_\gamma F_\gamma}{N_\gamma^2}-1\right)
K(m_\gamma)
\nonumber\\
&=
4a\left(
\frac{F_\gamma}{N_\gamma}
-\frac{N_\gamma}{r_\gamma}
\right)K(m_\gamma)
=\delta.
\end{align}
Here $m_\gamma=a^2/R_\infty^2$, and $K(m)$ is the complete elliptic integral of the first kind.

\bibliographystyle{aasjournal}
\bibliography{references.bib}
\end{document}